\documentclass[12pt, a4paper]{article}

\usepackage[utf8]{inputenc}
\usepackage{amsmath, amsthm, amssymb}
\usepackage{graphicx}
\usepackage{geometry}
\usepackage{setspace}
\usepackage{hyperref}
\usepackage{natbib}
\usepackage{booktabs}
\usepackage{authblk}
\usepackage{float}

\theoremstyle{plain}
\newtheorem{theorem}{Theorem}

\theoremstyle{definition}
\newtheorem{assumption}{Assumption}
\newtheorem{example}{Example}
\newtheorem{remark}{Remark}
\newtheorem{corollary}{Corollary}

\begin{document}
	
	\title{A Rank-Based Test for Dependent Censoring in Survival Analysis}
	
	\author[1]{Stylianos Tzortzakis\thanks{\href{https://orcid.org/0009-0007-4602-9887}{ORCID: 0009-0007-4602-9887} \\ Email: stzortza@math.uoa.gr}}
	\author[1]{Fotios Siannis\thanks{Corresponding author. \href{https://orcid.org/0000-0001-5456-300X}{ORCID: 0000-0001-5456-300X} \\ Email: fsiannis@math.uoa.gr}}
	\author[2]{Emmanouil Androulakis\thanks{\href{https://orcid.org/0000-0003-0738-8119}{ORCID: 0000-0003-0738-8119} \\ Email: mandroulakis@unipi.gr}}
	
	\affil[1]{Department of Mathematics, National and Kapodistrian University of Athens, Greece}
	\affil[2]{Department of Statistics and Insurance Science, University of Piraeus, Greece}
	
	\date{}
	
	\maketitle
	
	\begin{abstract}
		In survival analysis, the standard assumption of independent censoring is often unverifiable and may lead to biased inference if violated. In this paper, we propose a rank-based diagnostic procedure for assessing  dependent censoring within the Koziol-Green proportional hazards framework and its piecewise extensions. Working in the right-censoring setting and utilizing  copulas to represent the joint distribution, we establish conditions under which a constant conditional event probability yields independence. Under these conditions, we construct an exact and asymptotic Wilcoxon-type rank sum statistic based on the  observable ranks of censored observations, alongside a stratified piecewise formulation to accommodate non-proportional hazards instances. The test is distribution-free with respect to the marginal time scale and relies solely on observable crude quantities. Simulation results illustrate the operating characteristics of the test, and a real-world data application is provided to illustrate its practical utility.
		
		\vspace{1em}
		\noindent \textbf{Keywords:} Dependent Censoring, Rank-Based Test, Survival Analysis, Copulas
		
		\noindent \textbf{Mathematics Subject Classification:} 62N01, 62N03, 62G10
	\end{abstract}
	
	\section{Introduction}
	\label{intro}
	In survival analysis, the primary focus is on the time until a terminal event occurs, such as death or the recurrence of a disease. A major challenge in collecting such data is that complete event-time data are rarely observed. An incomplete observation, known as censoring, arises when the event of interest cannot be observed for a given subject due to loss to follow-up. It is a form of monotone coarsening because the event time is observed only through the available follow-up information.
	
	The literature distinguishes between three fundamental missing data mechanisms, which are often used as analogues in coarsened-data settings. These are Missing Completely At Random (MCAR), Missing At Random (MAR), and Missing Not At Random (MNAR), as presented by \cite{little2019}. In the survival context, a more precise formulation is given by coarsening at random; nevertheless, many authors use the MCAR/MAR/MNAR terminology because it is conceptually parallel and simple to grasp (\cite{lawless2003}). In the analysis of survival data, standard practice dictates that censoring operates in a way that is assumed to be independent of the survival process of interest, an assumption that corresponds to a MCAR or MAR mechanism. Independent censoring is closely related to, although not identical with, non-informative censoring, the latter meaning that the censoring process does not involve parameters of inferential interest to the failure time distribution. Therefore, under such conditions, the censoring distribution can often be ignored for likelihood or estimation purposes. In most standard settings, independent censoring implies non-informativeness, whereas independent but informative censoring requires a rather complicated and potentially artificial construction (\cite{emura2018}). Thus, the independence assumption is usually the more operationally important condition, allowing estimation of net quantities (\cite{Perme2011}), such as the survival function, by classical estimators such as Kaplan--Meier (\cite{kaplan1958}).
	
	However, the independence assumption is often unverifiable and clinically unrealistic in many scenarios. When dependent  censoring (MNAR/CNAR) is present, the probability of being censored is related to the event time, making estimates of net quantities prone to significant bias. This fundamental problem was highlighted by \cite{tsiatis1975}, who demonstrated that without further restrictive assumptions, the joint distribution of event and censoring times is non-identifiable from observable data. Recent work (\cite{2020identifiability}) proposes methodology based on copulas that attempt to address this problem. To address this difficulty, various approaches have been proposed, with the introduction of bounds for the survival function (\cite{peterson1976}) being one of the first. Furthermore, sensitivity analysis has long been an attractive option, where the event and censoring times share a joint distribution where the dependence may arise through some form of association between the parameters of the marginal distributions (  \cite{ScharfsteinRobins2002}, \cite{Siannis2004}, \cite{Siannis2005}) or copula functions (\cite{Escarela2003},  \cite{Domma2013}, \cite{Shih2018}). Focusing on the latter, Sklar’s theorem (\cite{sklar1959}) provides a powerful tool for modeling the joint survival of the failure and censoring times (\cite{nelsen2006}, \cite{Joe2014}), thereby helping copulas gain significant popularity. Alternatively, shared frailty models are widely utilized to capture dependence by introducing an unobserved latent variable common to both the failure time and the censoring mechanisms (\cite{Link1989}, \cite{HuangWolfe2002}, \cite{Emura2017}). Such formulations can serve as a special case of Archimedean copulas, where the copula generator is defined by the Laplace transform of the frailty distribution (\cite{MarshallOlkin1988}). A classic manifestation  is the shared Gamma frailty model, which is mathematically equivalent to the Clayton survival copula framework (\cite{Cox1984}). 
	
	Finally, the Inverse Probability of Censoring Weighting (IPCW) approach addresses informative censoring by incorporating auxiliary time-dependent covariates. By explicitly modeling the conditional survival probability of the censoring mechanism, this framework assigns inverse weights to uncensored individuals. This reweighting scheme aims to compensate for dependent censoring by assigning more weight to early censored cases and to support unbiased estimation of the failure-time distribution of interest (\cite{RobinsRotnitzky1992}, \cite{RotnitzkyRobins1995}, \cite{Willems2018}).
	
	In this paper, our intention is to study the behavior of censoring under a completely different perspective. This is, of course, extremely challenging to do under a completely general framework, so, to start with, we focus on modeling approaches where the event and censoring hazards are assumed proportional to each other. This assumption is not new and it was initially discussed by \cite{koziol1976}, being known as the Koziol-Green model ever since. More specifically, we develop a rank-based diagnostic test for detecting dependent censoring given that our modeling approach is correct. We show that, under the Koziol-Green framework and a specific identifiability assumption regarding the crude hazards, the (conditional) probability of an event can be shown to be constant, implying global independence of the failure time and censoring processes within the stated model class. The proposed test is distribution-free with respect to the marginal time scale and utilizes the distribution of the observed  ranks of the censored observations. This methodology sets the foundations for a test that will enable researchers to easily assess the rank implications of the independence assumption from observable data, thereby improving the reliability of conclusions in studies susceptible to informative missingness.
	
	The remainder of this paper is organized as follows. In Section 2, we establish the theoretical framework with three main theorems, unraveling the central role of the Koziol-Green model in connecting counterfactual copula representations directly to observable  conditional probabilities, which ultimately culminates in the introduction of our proposed rank-based test. Section 3 provides a comprehensive simulation study that validates our proposed test and tests its limits under various sample sizes and different scenarios. In Section 4, we demonstrate the practical utility of our methodology through a real data application on the Mayo Clinic primary biliary cirrhosis (PBC) dataset, where we also employ a piecewise extension of our proposed methodology to accommodate non-proportional baseline structures. Finally, Section 5 concludes the paper with a discussion about the methodological strengths of relying on observable crude quantities, addressing the limitations tied to our structural assumptions and outlining potential directions for future research.
	
	\section{ Identifiability Conditions and Rank-Test Construction}
	\label{sec:1}
	
	\subsection{Survival Setting Formulation and the Koziol--Green Model}
	\label{sec:2}
	We begin by introducing the necessary notation. Throughout this paper, the random variables for event times $T$ and censoring times $U$ are assumed to be absolute continuous non-negative random variables. We denote by $f_{T},S_{T},h_{T}$ the net density, survival and hazard functions of the event process and with  $f_{U},S_{U},h_{U}$ the same functions for the censoring process respectively. As 'net', under the competing risks framework, we describe the functions that govern the behavior of one of the competing causes of failure (say $T$ or $U$ in our case) in the hypothetical scenario where the remaining cause of failure has been eliminated. Furthermore, we utilize the observable counterparts of these quantities, denoted with the index $\mathrm{cr}$, often referred to as crude or cause-specific quantities. Crucially, net quantities describe a hypothetical setting whereas crude quantities represent the actual observable structure. Formal definitions for net and crude quantities are provided by \cite{Crowder2001}. 
	
	The introduction of $T$ and $U$ as the random quantities of interest immediately
	\noindent
	implies that we have adopted the counterfactual competing risks setting where every subject has an event time $T$ and a competing (censoring) time $U$ and we observe the one that comes first. Therefore, we observe $X=\min(T,U)$ and the event indicator $\delta=I(T\leq U)$. This is the prevalent way of modeling survival data and it leads to an underlying joint density $f_{T,U}$ which can be easily derived from the observed data under the assumption of independence.  Furthermore, this setup naturally gives rise to the framework of copulas where the joint survival function, through Sklar's theorem, can be expressed as  
	
	\begin{equation*}
		S_{T,U}(t,u)=C_{\theta}(S_{T}(t),S_{U}(u)).
	\end{equation*} 
	This means that the joint survival can be written as a function of the two marginals that also includes parameter $\theta$ that governs the association between the two processes. However, another way of modeling survival data could be directly through the pair $(X,\delta)$. Under this framework, $X$ represents any event (failure or censoring) and is fully observable, which means that we can estimate $f_X$ directly from the data. At the same time, $\delta$ is also observable. It can be seen as a binary indicator that runs through time with the probability of observing an event being the unquestionable quantity of interest and the joint $f_{X,\delta}$ also open to investigation. This formulation has received limited attention in the literature, and one possible reason is that it blends $T$ and $U$ under $X$ making it impossible to discuss anything about $T$ unless $f_{X,\delta}$ is assumed known. It will, however, prove useful in the investigation of informative censoring considered in this paper.   
	
	Let us now assume that the Koziol-Green model holds. This means that the survival distributions of $T$ and $U$ are connected through a positive constant $\gamma$ according to the relationship 
	\begin{equation*}
		S_{U}(t)=S_{T}(t)^{\gamma}.
	\end{equation*}
	This yields an equivalent form based on hazard functions $h_{U}(t)=\gamma h_{T}(t)$, which implies proportionality between hazards. Originally used for goodness-of-fit testing, our approach incorporates this model to detect deviations from the assumption of independent censoring. The broad utility of the Koziol-Green model in survival analysis stems from its flexibility and compatibility with established methodologies. Practically, it  accommodates a wide range of standard distributional scenarios for the event time $T$ and censoring time $U$, including the Exponential and Rayleigh distributions as well as Weibull and Gompertz, provided that shape parameters are the same. Beyond this parametric adaptability another advantage lies in its ability to naturally extend into standard survival analysis models. Widely used Proportional Hazards (PH) models can be readily deployed, provided the Koziol-Green property holds for the baseline quantities. Accelerated Failure Time (AFT) can also be considered under further assumptions about the baseline hazards. Moreover flexible variations of this model are also used as in \cite{Braekers2011}. Consequently, the model serves as a useful and highly versatile tool.
	
	To start with, let us assume a PH model for $T$ and $U$, written as
	\begin{equation*}
		h_{T}(t)=\exp(\beta_{T}^{'}x_{T})h_{0T}(t) \ \ \ \text{and} \ \ \
		h_{U}(t)=\exp(\beta_{U}^{'}x_{U})h_{0U}(t),
	\end{equation*}
	where $x_T$ and $x_U$ are vectors with explanatory covariates associated with $T$ and $U$ respectively and $\beta_{T}$ and $\beta_{U}$ are the corresponding parameter vectors. In the absence of time-dependent covariates and under the assumption of proportionality in the baseline hazards (Koziol-Green holds for the baselines) $h_{0U}(t)=\gamma h_{0T}(t)$, we get 
	\begin{equation*}
		\frac{h_{T}(t)}{h_{U}(t)} 
		= \gamma^{-1} \exp \left( \beta_{T}^{'}x_{T} - \beta_{U}^{'}x_{U} \right),
	\end{equation*}
	which is independent of time. 
	
	Before proceeding to our main theoretical results, it is useful to contextualize our diagnostic strategy. 
	More specifically, the conditional probability of observing a true event at the observed time $x$, denoted as $P(\delta=1|X=x)$, serves as our primary focal point. We choose to build our arguments around the counterfactual copula representation
	because it provides an exceptionally elegant and convenient tool for mapping complex joint survival behaviors; however, we emphasize that this structural formulation is not strictly necessary for the practical implementation of our framework. By linking the counterfactual copula representation directly to this observable conditional probability, we construct a formal, testable hypothesis for dependent censoring without specifying the exact parametric form of the underlying  hazards of $T$ and $U$.
	
	\subsection{ Characterization of Conditional Event-Censoring Probabilities}
	\label{sec:3}
	
	In this section, we establish the theoretical background to the proposed test and present the necessary foundational assumptions. To better understand the modeling structure related to the survival pair $(X,\delta)$ we focus on the conditional event probability $P(\delta=1|X=x)$, with analogous derivation for censoring $P(\delta=0|X=x)$. Utilizing the counterfactual setting, we get the following:
	\begin{align}
		\label{eventcontprob}
		P(\delta=1|X=x) &= \frac{P(T=x,U>x)}{f_{X}(x)} = \frac{\lim_{h\rightarrow
				0^{+}}\frac{P(x\leq T<x+h,U>x)}{h}}{f_{X}(x)} & \\  \nonumber
		&= \frac{-\lim_{h\rightarrow  0^{+}}\frac{P( T>x+h,U>x)-P(T\geq
				x,U>x)}{h}}{f_{X}(x)} =\frac{-\frac{\partial S(t,u)}{\partial
				t}|_{t=x,u=x}}{f_{X}(x)}.&        
	\end{align}
	Consequently, the probability in (\ref{eventcontprob}) can be expressed through the joint survival between $T$ and $U$, making straightforward the use of the copula representation. Assuming differentiability of the survival copula we get 
	\begin{equation}
		\label{eventprobcopula}
		P(\delta=1|X=x)=\frac{-\frac{\partial C (S_{T}(t),S_{U}(u))}{\partial
				t}|_{t=x,u=x}}{f_{X}(x)}        
		=\frac{f_{T}(x)\frac{\partial C (a,b)}{\partial
				a}|_{a=S_{T}(x),b=S_{U}(x)}}{f_{X}(x)}.
	\end{equation} 
	By the law of total probability, the denominator in (\ref{eventprobcopula}) expands to 
	\begin{equation*}
		f_{X}(x)=f_{T}(x)P(U>x|T=x)+f_{U}(x)P(T>x|U=x).
	\end{equation*}
	Expressing the conditional probabilities $P(U>x|T=x)$ and $P(T>x|U=x)$ through the copula yields
	\begin{equation*}
		f_{X}(x)=f_{T}(x)\frac{\partial C (a,b)}{\partial
			a}|_{a=S_{T}(x),b=S_{U}(x)}+f_{U}(x)\frac{\partial C (a,b)}{\partial
			b}|_{a=S_{T}(x),b=S_{U}(x)}.
	\end{equation*}
	Substituting this expression into (\ref{eventprobcopula}) gives the final copula-based form for the conditional event probability 
	\begin{equation}
				\label{final}
		P(\delta=1|X=x)
		=\frac{f_{T}(x)\frac{\partial C (a,b)}{\partial
				a}|_{a=S_{T}(x),b=S_{U}(x)}}{f_{T}(x)\frac{\partial C (a,b)}{\partial
				a}|_{a=S_{T}(x),b=S_{U}(x)}+f_{U}(x)\frac{\partial C (a,b)}{\partial
				b}|_{a=S_{T}(x),b=S_{U}(x)}}.
	\end{equation}
	
Formula (\ref{final}) is the cornerstone of our development as it illustrates that the conditional probability of an event or censoring is time dependent under any dependent mechanism between $T$ and $U$. The following theorems highlight that in order to develop a test that dictates whether our data have informative censoring we must rely on the Koziol-Green model to formally create a null hypothesis that implies independence only when (\ref{final}) is constant.
	
	\begin{theorem}
		If $T$ and $U$ are independent and the Koziol--Green assumption holds, then the conditional probability of an event is constant, $P(\delta=1|X=x)=p$.
	\end{theorem}
	\begin{proof}
		Assume that $T$ and $U$ are independent. Then $C(u,v)=uv$ and the probability simplifies to 
		\begin{equation*}
			P(\delta=1|X=x)=\frac{f_{X,\delta}(x,1)}{f_{X}(x)}
			=        \frac{f_{T}(x)S_{U}(x)}{f_{T}(x)S_{U}(x)+f_{U}(x)S_{T}(x)}.
		\end{equation*}        
		By the Koziol--Green property, this probability can be shown to be constant. Indeed, we have
		\begin{align}
			P(\delta=1|X=x) &= \frac{f_{T}(x)S_{U}(x)}{f_{T}(x) S_{U}(x)+f_{U}(x)S_{T}(x)} =
			\frac{1}{1+\frac{f_{U}(x)S_{T}(x)}{f_{T}(x)S_{U}(x)}} &\\ \nonumber
			&= \frac{1}{1+\frac{h_{U}(x)}{h_{T}(x)}} = \frac{1}{1+\gamma} = p.
		\end{align}
	\end{proof}
	
	At this point we present an example to illustrate the need for the Koziol-Green assumption in Theorem 1. 
	\begin{example}[Independence alone can lead to time-dependent $P(\delta=1|X=x)$] \label{Example}  
		Consider independent  Weibull distributions with different rate as well as shape parameters. 
		That is, if we assume $h_{T}(t)=\alpha_{T}\lambda_{T} t^{\alpha_{T}-1}$, $h_{U}(u)=\alpha_{U}\lambda_{U} u^{\alpha_{U}-1}$, where $\alpha_{T}, \alpha_{U}$ are the shape parameters with $\alpha_{T}\neq \alpha_{U}$ and $\lambda_{T}, \lambda_{U}$ the rate parameters, then clearly 
		
		\begin{equation*}
			P(\delta=1|X=x)=	\frac{\alpha_{T}\lambda_{T} x^{\alpha_{T}-1}}{\alpha_{T}\lambda_{T} x^{\alpha_{T}-1}+\alpha_{U}\lambda_{U} x^{\alpha_{U}-1}}=p(x).
		\end{equation*}
	\end{example}	
	Theorem 1 demonstrates that independence alone does not guarantee that the event probability is independent of observed time $X$; the Koziol--Green assumption is also required. The following Theorem 2 provides a converse statement: a constant conditional probability $P(\delta=1|X=x)$ can ensure independence. Before presenting Theorem 2, we formalize the necessary assumption connecting the crude and net hazards.
	
	\begin{assumption}
				\label{assumption1}
		For every $p \in (0,1)$ there exists a constant  $\alpha=p/(1-p) \in (0,\infty)$ such that
		\begin{equation*}
			h^{\mathrm{cr}}_{T}(x)=\alpha h^{\mathrm{cr}}_{U}(x) \quad \Rightarrow \quad
			h_{T}(x)=\alpha h_{U}(x),
		\end{equation*}
		for all $x$ in the support under consideration.
	\end{assumption}
	
	This assumption forms the foundation of the test that will follow, where the null hypothesis $H_{0}$ assumes independent censoring and the alternative $H_{1}$ detects dependent censoring. Notably, Assumption \ref{assumption1} is practically reasonable because it places no parametric or shape restrictions on the individual net or crude hazards, allowing them to evolve arbitrarily over time while operating solely on their ratio, which stabilizes and smooths the relative hazard dynamics across follow-up. More specifically, Assumption 1 is a structural identifiability condition whose observable counterparts, $h^{\mathrm{cr}}_{T}(x)$ and $h^{\mathrm{cr}}_{U}(x)$, can be empirically assessed from the observed data. A useful diagnostic is obtained by smoothing the crude subdensities using kernel estimates (\cite{Hastie2008}).   
	
	\begin{theorem}
		Given Assumption 1, if the conditional probability $P(\delta=1|X=x)=p$  for arbitrary $p\in(0,1) \setminus \{\frac{1}{2}\}$ is constant, then $T$ and $U$ are independent.
	\end{theorem}
	\begin{proof}
		See  \ref{app:proofs}.        
	\end{proof}  
	
	\begin{remark}[Regularity Condition for Theorem 2]
		The unique identification of independence between $T$ and $U$ in Theorem 2 relies on the mild regularity condition that $p\neq \frac{1}{2}$. In the theoretical  case where the target censoring rate is exactly $50\%$ ($p=1/2$), the proportionality of the hazards dictates that the marginal survival functions are identical, i.e. $S_{T}(t)=S_{U}(t)$. Under this strict marginal symmetry, the underlying partial differential equation that governs the dependence structure resolves to a trivial identity, resulting in an observational equivalence where  dependence structures can mimic independence. By assuming $p\neq \frac{1}{2}$ the resulting asymmetry between the marginal distributions ensures that the theorem uniquely and rigorously identifies independence. The practical implications of this $50\%$  case are further detailed in the simulation in Section 3.
	\end{remark}
	
	Collectively, Theorems 1 and 2 establish a powerful equivalence class under Assumption \ref{assumption1}. Assessing dependent censoring is interpreted as testing whether the conditional probability of an event remains constant across observed times. This equivalence paves the way for a non-parametric, rank-based testing procedure. Should this equivalence be violated, the resulting departures can be accommodated using the generalization framework discussed in  Section 2.5.
	
	\subsection{Null Distribution of the Observable Ranks}
	\label{sec:4}
	We now translate these theoretical properties to the ranks of the observed times. Rank-based methods are particularly advantageous in survival analysis because they are robust to outliers and invariant to monotonic transformations of time. By utilizing ranks, we bypass the need to specify the exact parametric family of the baseline hazards, thereby preserving the distribution--free nature of the proposed test conditional on the stated structural assumption.
	
	Let
	\begin{equation*}
		R_i=\sum_{\ell=1}^{N}I(X_{\ell}\leq X_i),\qquad i=1,\ldots,N,
	\end{equation*} 
	be the rank of $X_i$ among the observed times. We define the extended event and censoring ranks as
	\begin{equation*}
		R_i^{T,*}=\delta_i R_i,\qquad R_i^{U,*}=(1-\delta_{i})R_i,\qquad i=1,
		\ldots,N.
	\end{equation*}
	
	These extended ranks include the observed ranks alongside zeros for observations not belonging to the corresponding group. The observed event ranks are $\{R_i;\delta_i=1\}$, and the observed censored ranks are $\{R_i;\delta_i=0\}$.
	
	\begin{theorem}
		Under the null hypothesis of independence, i.e., $P(\delta=1\mid X=x)$ is constant, and conditional on the event status, the individual ranks of both the events and the censored observations follow a discrete uniform distribution.
	\end{theorem}
	\begin{proof}
		See  \ref{app:proofs}.
	\end{proof}
	
	Theorem 3 forms the backbone of our statistical test. It demonstrates that by conditioning on the event status under the assumption of constant conditional event probability, the complex underlying survival distributions are effectively stripped away, reducing the behavior of the ranks to a standard discrete uniform distribution.

	\subsection{The Censored Rank-Sum Test Statistic}
	
	The general idea of the test is the following. In a survival study, it is important to understand what our expectation would be regarding the distribution of censoring events across study time. Given that the probability of event (censoring) is constant, an unusual concentration of censored observations at the extremes of the follow-up period suggests a potential departure from the null hypothesis in rank-based tests.
	Therefore, the observed  censored rank sum  of $R(U_{i})=R_i^{U,*}|\delta_{i}=0$ for each $i$  provides a natural two-sided statistic: 
	\begin{eqnarray*}
	W_N=\sum_{i=1}^{m}R(U_i),\qquad \text{reject for } W_N>c_1 \text{ or } W_N<c_2.
	\end{eqnarray*}
	We operate under the family of Koziol and Green models. As a result supposing that the model is correctly specified, under the null hypothesis $H_{0}$ of independent censoring, Theorem 3 implies that the event and censoring labels are randomly allocated among the observed ranks. Consequently, any systematic departure under the alternative hypothesis $H_{1}$ suggests the presence of dependent censoring. 
	
	Assuming a sample of $N$ total observations, with $m$ censored observations and $n=N-m$ events, the exact null probability mass function of the censored rank-sum statistic $W_N$ is given by
\begin{eqnarray*}
	P(W_N=\kappa\mid m)
	=
	\frac{
		\#\left\{
		A\subset\{1,\ldots,N\}: |A|=m,\ \sum_{r\in A}r=\kappa
		\right\}
	}{
		\binom{N}{m}
	}.
	\end{eqnarray*}
	For large $N$, the standardized statistic 
	\begin{equation}
		Z = \frac{W_N-m(N+1)/2}{\sqrt{m(N-m)(N+1)/12}}
	\end{equation}
	approximately follows the standard normal distribution, offering the usual large--sample two--sided test (\cite{Lehmann1975}). 
	Additionally, it is worth noting that for large $N$, the underlying discrete uniform distribution of the individual ranks effectively becomes a continuous uniform distribution.
	
	While continuous time-to-event models assume that the probability of tied observations is zero, tied survival times frequently arise in practical clinical applications due to rounding or grouped measurement scales. To address this, we adopt the standard mid-rank approach, assigning tied observations the average of the ranks they would have otherwise spanned. It should be noted that the presence of extensive ties alters the exact null distribution. For large $N$ with tied data, the variance of the standardized statistic $Z$ is adjusted by subtracting a tie correction factor, giving 
	$$
	V_{tied}=\frac{m(N-m)(N+1)}{12}-\frac{m(N-m)\displaystyle\sum_{i\in
			\{\text{distinct rank}\}}(t_{i}^3-t_{i})}{12N(N-1)},
	$$
	where $t_{i}$ is the number of observations at the i-th distinct observed time.
	
	\subsection{Piecewise Extension for Non-Proportional Hazard Regimes}
	\label{piecewise}
	
	The rank-based procedure developed in Sections 2.2--2.4 relies on the global proportionality condition in Assumption 				\ref{assumption1} including the rich family of Koziol-Green models. In practice however this condition can be violated when the crude subdensities $f_{T}^{cr}$ and $f_{U}^{cr}$ intersect, indicating a structural shift in relative risk over follow-up time. To accommodate such non-proportional deviations and localize the specific time intervals in which dependent censoring occurs, we partition the time support into $G$ disjoint intervals $\{I_{g}\}_{g=1}^{G}$, where $I_{g} = [t_{g-1}, t_{g})$ with $0 = t_{0} < t_{1} < \dots < t_{G} = \infty$, and relax Assumption 1 to hold locally within each temporal stratum.
	
	\begin{assumption}
		\label{piecewise assumption}
		For each temporal stratum $I_{g}$ ($g = 1, \dots, G$) and for each $p_g=P(\delta = 1 \mid X = x) \in (0,1)$, there exists a constant $\alpha_{g} > 0$ with $\alpha_{g}=\frac{p_g}{1-p_g}$ such that
		\begin{equation*}
		h_{T}^{cr}(x) = \alpha_{g} h_{U}^{cr}(x) \implies h_{T}(x) = \alpha_{g} h_{U}(x), \qquad \forall x \in I_{g}.
		\end{equation*}
	\end{assumption}
	
	Let $\mathcal{S}_{g} = \{i \in \{1, \dots, N\} : X_{i} \in I_{g}\}$ denote the sub-cohort of size $N_{g} = |\mathcal{S}_{g}|$ observed in interval $I_{g}$. We  define the within-stratum local ranks
	\[
	R_{i}^{(g)} = \sum_{l \in \mathcal{S}_{g}} I(X_{l} \le X_{i}), \qquad i \in \mathcal{S}_{g}.
	\]
	
	\begin{corollary}[Piecewise Identifiability and Local Rank Null Distribution]
		\label{piecewise corollary}
		Suppose Assumption \ref{piecewise assumption} holds on the partition $\{I_{g}\}_{g=1}^{G}$.
		\begin{enumerate}
			\item If $P(\delta = 1 \mid X = x) = p_{g}$ for arbitrary $p_g \in (0,1) \setminus \{\frac{1}{2}\}$ is constant on $I_{g}$, then $T$ and $U$ satisfy  independence and local proportional hazards $h_{T}(x) = \frac{p_{g}}{1 - p_{g}} h_{U}(x)$ for all $x \in I_{g}$.
			\item Under the null hypothesis of independent censoring within $I_{g}$, the local censored ranks $\{R_{i}^{(g)} : i \in \mathcal{S}_{g}, \, \delta_{i} = 0\}$ are distributed as a simple random sample  without replacement from $\{1, \dots, N_{g}\}$ and in particular each individual censored rank follows a discrete uniform distribution on $\{1, \dots, N_{g}\}$.
		\end{enumerate}
	\end{corollary}
	
	\begin{proof}
	Direct consequence of Theorems 2 and 3. 
	\end{proof}
	
	Corollary \ref{piecewise corollary} enables targeted detection of dependent censoring within specific phases of follow-up. For each interval $I_{g}$ ($g = 1, \dots, G$), we compute the local censored rank-sum statistic
	\begin{equation*}
	W_{N_{g}}^{(g)} = \sum_{i=1}^{m_{g}}R(U_i^{(g)}),\:g\in \{1,\dots,G\}
\end{equation*}
	and its standardized version
	\begin{equation*}
	Z_{g} = \frac{W_{N_{g}}^{(g)} - m_{g}(N_{g} + 1)/2}{\sqrt{V_{g}}},
\end{equation*}
	where $m_{g}$ denotes the number of censored observations in $I_{g}$ and  $V_{g} = \frac{m_{g}(N_{g} - m_{g})(N_{g} + 1)}{12}$ (or its tie-adjusted counterpart $V_{g,tied}$ defined analogously to Section 2.4). Under local independence on $I_{g}$, $Z_{g} \xrightarrow{d} \mathcal{N}(0,1)$ as $N_{g} \to \infty$.
	
	Because the partition $\{I_{g}\}_{g=1}^{G}$ splits the cohort into mutually exclusive subsets, the statistics $Z_{1}, \dots, Z_{G}$ are  independent conditional on $N_1,\dots, N_G$, asymptotically independent and test distinct local hypotheses corresponding to different hazard regimes. In diagnostic screening aimed at identifying which temporal phases exhibit informative censoring prior to model adjustment, evaluating each $Z_{g}$ directly against the standard normal reference distribution preserves localization without pooling across heterogeneous regimes. When $G \ge 2$ strata are evaluated simultaneously and strict family-wise Type~I error control is desired, the individual two-sided $p$-values $p_{1}, \dots, p_{G}$ can be adjusted using standard multiplicity corrections such as the Bonferroni  or Holm--Bonferroni  procedures.
	
	\section{Simulation Study}
	\label{sec:5}
	
	In this section we present a simulation study. We consider several data-generating schemes and assume that the marginal distributions follow the Weibull distribution with the usual survival analysis parametrization with      
	$$
	S_{W}(t)=\exp(-\lambda_{W} t^{\alpha_{W}}),
	$$
	where $W=T$ or $U$, $\lambda_W$ is the rate parameter and $\alpha_W$ the shape parameter. We use the following dependence structures:\\
	a) The Clayton copula 
	$$	C(u,v)=\Big(u^{-\theta}+v^{-\theta}-1\Big)^{-\frac{1}{\theta}},$$ 
	where $\theta>0$ is the association parameter and Kendall's Tau  $\tau=\frac{\theta}{\theta+2}.$\\ 
	b) The Frank copula 
	$$	C_{\theta}(u, v) = -\frac{1}{\theta} \ln \left( 1 + \frac{(e^{-\theta u} -
		1)(e^{-\theta v} - 1)}{e^{-\theta} - 1} \right),$$
	where $\theta \neq 0$ is the association parameter, Kendall's Tau $\tau = 1 - \frac{4}{\theta} \left[1- D_1(\theta)  \right]$ and $D_{1}(\theta)$ the Debye function.\\
	c) The Gaussian copula
	$$	C_{\theta}(u, v) = \Phi_{\theta} \left( \Phi^{-1}(u), \Phi^{-1}(v) \right),$$
	where $\theta \in [-1,1]$ is the association parameter and Kendall's Tau $        \tau = \frac{2}{\pi} \arcsin(\theta)$.
	
	To evaluate the empirical Type I error and power of the proposed rank-sum test, Monte Carlo simulations were conducted. The performance of the test was evaluated across various sample sizes $N\in \{50,100,200,500,1000,10000\}$ with $10000$ independent replications per scenario and evaluated at a nominal significance level of $\alpha=0.05$. The true events $T$ and censoring times $U$ were generated under both independent and dependent censoring scenarios. Under the primary configurations, $T$ was drawn from a Weibull distribution with a fixed rate parameter $\lambda_{T}=0.7$ and shape parameter $\alpha_{T}=1$ (Exponential distribution). 
	
	To induce dependent censoring, the joint distribution of $T$ and $U$ was constructed using the specific copula functions (Clayton, Frank, and Gaussian) in order to capture positive and negative dependence, as well as a non-Archimedean copula structure. For a specified level of Kendall's $\tau\in \{-0.75,0.75\}$ the corresponding copula parameter $\theta$ was calculated using the established inverse relationship $\theta=f^{-1}(\tau)$, where $f$ is the corresponding Kendall's Tau function for each copula family. The Clayton copula was evaluated only for positive dependence, due to its parameter domain restrictions. Bivariate uniform random vectors were drawn from each copula family. The continuous event and censoring times were generated by applying the inverse cumulative distribution functions (quantile functions) to the uniform margins. 
	
	Furthermore, in order to test the robustness of the method against misspecified proportional hazards structures, an additional scenario was generated where $T$ has shape $\alpha_{T}=2.5$, rate $\lambda_{T}=1$ and $U$ has shape $\alpha_{U}=0.8$,  with the rate to be specified according to various target values for the censoring proportion. The calibration of the target censoring proportion was performed according to a numerical root--finding method (\cite{Brent1973}). For each unique combination of copula mechanism, Kendall's $\tau$, and target censoring proportion $\kappa \in\{0.3,0.4,0.5,0.6\}$ an objective function was defined to estimate the empirical probability of censoring, $P(U<T)$, based on a pilot cohort of $50,000$ simulated pairs. The root-finder iteratively adjusted the censoring parameter $\lambda_{U}$ within the interval $[0.01,15]$ until the condition $P(U<T)-\kappa=0$ was satisfied, ensuring exact adherence to the desired censoring proportions across all independent and dependent simulation scenarios.
	
\begin{figure}[htbp]
		\centering
		\includegraphics[width=\textwidth]{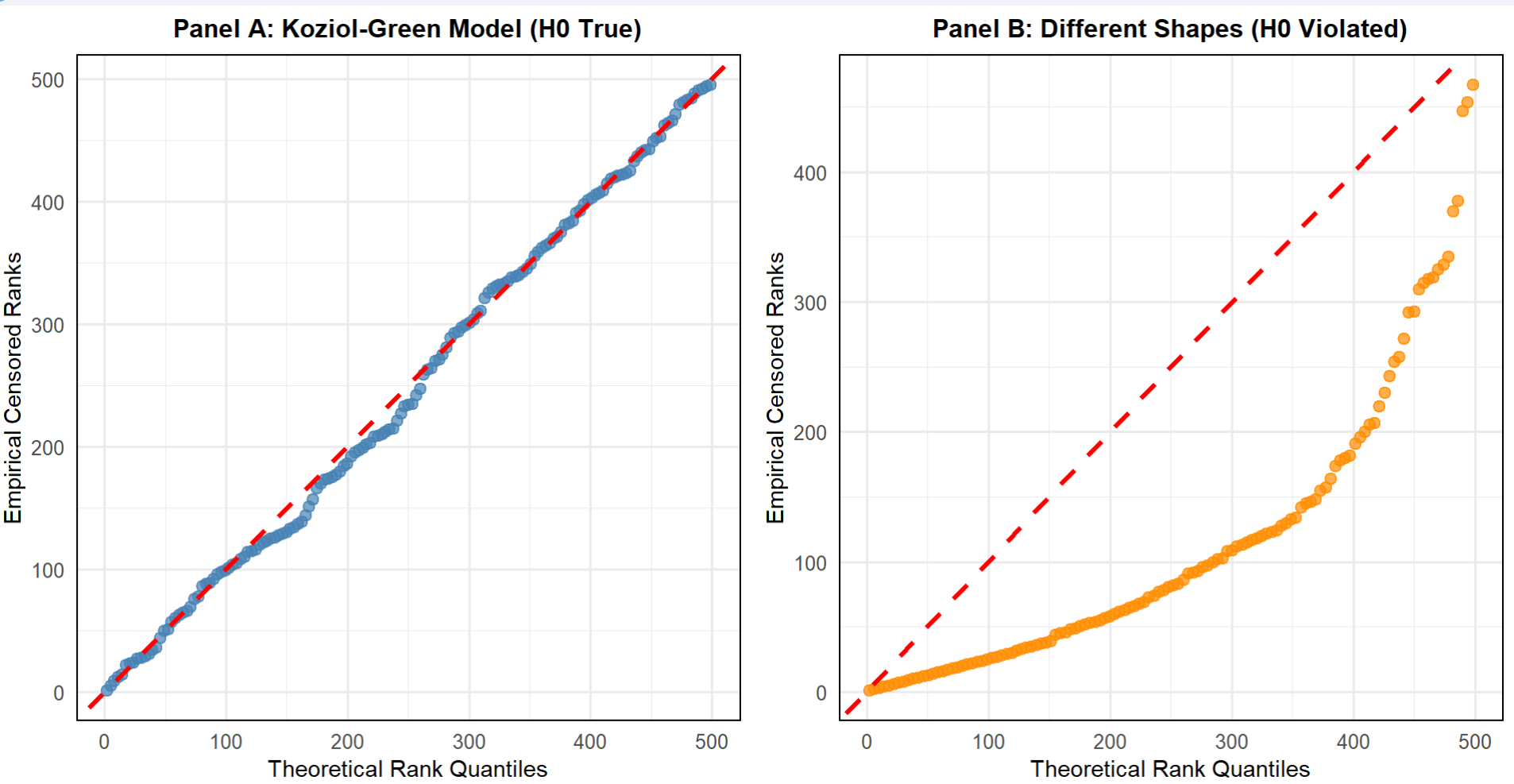}
		\caption{Q--Q plots of empirical censored ranks against theoretical uniform rank quantiles under two independent censoring scenarios with approximately $30\%$ censoring and $N=500$. Panel A corresponds to the Koziol--Green model, whereas Panel B corresponds to independent Weibull margins with unequal shape parameters.}
		\label{fig:qq}
	\end{figure}

	First, Figure \ref{fig:qq} displays Q-Q plots of the censored ranks against the theoretical uniform rank quantiles, illustrating how the censored ranks can provide an empirical diagnostic for the validity of $H_{0}$. We consider two independent scenarios. The first satisfies the Koziol-Green model, whereas the second violates it. In Panel A, we assume that the shape parameters are equal to 1, corresponding to exponential margins and constant probability $p = 0.7$, whereas in Panel B we use different shapes, with $\alpha_T=2.5$ and $\alpha_U=0.8$. As expected, the censored ranks closely follow the diagonal in Panel A, while a clear deviation from the straight line is observed in Panel B. This illustrates that independence alone is not sufficient for the proposed rank-null distribution; the Koziol-Green condition or an appropriate proportional-structure analogue is also required.
	
	We further  investigate the performance of the proposed test under five different schemes. In Table \ref{tab:rejection_rates} below, as well as in Tables  B1, B2, B3, B4, B6 in \ref{app:simulations}, we perform a Monte Carlo simulation under a valid $H_{0}$  and under two types of violation a) dependent censoring and b) misspecification of the Koziol-Green model. The mean and variance of the test statistic $\sum_{j=1}^{m}R(U_{j})$ are extracted to be exactly the same as in the Wilcoxon rank sum test. We focus on the usual case for survival data ($N\geq 50$). Therefore, we assume that the standardized version of the test statistic follows the  standard Normal distribution. Our intention is to investigate the Monte Carlo rejection proportions for the different sample sizes $N$. It is observed that in the independent scenario with Exponential marginal distributions (valid null hypothesis) the rejection rate corresponds to the type I error and is correctly specified for significance level $\alpha=0.05$, even for the smallest sample sizes. In the case of model misspecification (violation of the Koziol-Green assumption) the test quickly captures this deviation and we observe that the rejection rate is very high for all sample sizes. In the dependence schemes  we assume exponential marginal distributions and the three copula structures. 
	
	\begin{table}[htbp]
		\caption{Rejection Rates across Scenarios (Iterations: 10000, Target Censoring: \textbf{30\%}, $\tau$ = 0.75)}
		\label{tab:rejection_rates}
		\centering
		\begin{tabular}[t]{cccccc}
			\toprule
			\textbf{Sample Size} & \textbf{Exponential} & \textbf{Clayton} & \textbf{Frank} & \textbf{Gaussian} & \textbf{Weibull}\\
			\textbf{(N)} & \textbf{(Type I Error)} & \textbf{(Power)} & \textbf{(Power)} & \textbf{(Power)} & \textbf{(Misspecified)}\\
			\midrule
		50 & 0.047 & 0.141 & 0.091 & 0.100 & 0.952\\
		100 & 0.049 & 0.246 & 0.121 & 0.150 & 0.999\\
		200 & 0.048 & 0.448 & 0.183 & 0.263 & 1.000\\
		500 & 0.050 & 0.823 & 0.355 & 0.557 & 1.000\\
		1000 & 0.047 & 0.984 & 0.615 & 0.848 & 1.000\\
		\addlinespace
		10000 & 0.050 & 1.000 & 1.000 & 1.000 & 1.000\\
		
			\bottomrule
		\end{tabular}
	\end{table}
	
	In Table \ref{tab:rejection_rates 9} using the Clayton copula it is observed that as the association becomes weaker (smaller $\tau$) the process of detecting the dependence  requires a larger sample size. The $\theta$ parameters in the table correspond to roughly $0.3$, and exactly $0.5$ and $0.6$ Kendall's tau values. 	We observe that the test for these copulas has limited power at small sample sizes, but the rejection rate increases as the sample size increases. Consequently, small sample sizes lack the empirical resolution to systematically distinguish these departures from random allocation, whereas larger sample sizes successfully accumulate enough rank information to drive the test statistic into the critical rejection region.
	
	\begin{table}[htbp]
		\caption{Rejection Rates under the Clayton Copula with different association parameters  (Iterations: 10000, Target Censoring: \textbf{30\%})}
		\label{tab:rejection_rates 9}
		\centering
		\begin{tabular}[t]{lccc}
			\toprule
			\textbf{Sample Size (N)} & \textbf{$\theta=1$ } & \textbf{$\theta=2$} & \textbf{$\theta=3$}\\
			\midrule
		50 & 0.054 & 0.079 & 0.100\\
		100 & 0.066 & 0.105 & 0.156\\
		200 & 0.082 & 0.177 & 0.277\\
		500 & 0.132 & 0.372 & 0.572\\
		1000 & 0.204 & 0.630 & 0.849\\
		\addlinespace
		10000 & 0.952 & 1.000 & 1.000\\
			\bottomrule
		\end{tabular}
	\end{table}   
	
	Closing this section, we empirically demonstrate the theoretical case outlined in Remark 1, with the results presented in Tables \ref{tab:rejection_rates 3} and Table B5 in \ref{app:simulations}. Specifically, when the target censoring proportion $\kappa$ reaches exactly $0.5$, the empirical power of the test collapses to the nominal size ($\approx 0.05$) despite the presence of strong structural dependence. This severe inflation of the Type II error perfectly illustrates the ``camouflage" effect of the 50\% singularity. Because the data generation utilizes symmetric copulas and the 50\% rate forces identical marginal distributions, the conditional probability of an observation being an event remains rigidly constant across all time points. Consequently, the highly dependent data perfectly masquerades as independent data, yielding a uniform distribution of ranks that completely blinds the rank-sum statistic $W_N$ to the underlying correlation. This empirical blind spot explicitly validates the mathematical necessity of the $p \neq 1/2$ regularity condition for the unique identifiability of  independence.
	
	\begin{table}[htbp]
		\caption{Rejection Rates across Scenarios (Iterations: 10000, Target Censoring: \textbf{50\%}, $\tau$ = 0.75)}
		\label{tab:rejection_rates 3}
		\centering
		\begin{tabular}[t]{cccccc}
			\toprule
			\textbf{Sample Size} & \textbf{Exponential} & \textbf{Clayton} & \textbf{Frank} & \textbf{Gaussian} & \textbf{Weibull}\\
			\textbf{(N)} & \textbf{(Type I Error)} & \textbf{(Power)} & \textbf{(Power)} & \textbf{(Power)} & \textbf{(Misspecified)}\\
			\midrule
			50 & 0.050 & 0.048 & 0.050 & 0.048 & 0.991\\
			100 & 0.046 & 0.051 & 0.052 & 0.050 & 1.000\\
			200 & 0.052 & 0.051 & 0.054 & 0.048 & 1.000\\
			500 & 0.051 & 0.054 & 0.051 & 0.051 & 1.000\\
			1000 & 0.048 & 0.047 & 0.053 & 0.050 & 1.000\\
			\addlinespace
			10000 & 0.048 & 0.053 & 0.052 & 0.052 & 1.000\\
			
			\bottomrule
		\end{tabular}
	\end{table}
	
	\section{Empirical Application: The Mayo Clinic PBC Study}
	\label{sec:6}
	
	To demonstrate the practical utility and flexibility of our proposed methodology, we applied the rank-based test to the well-known Mayo Clinic primary biliary cirrhosis (PBC) dataset ($N=418$) (\cite{1989prognosis}). In this widely studied cohort, the primary clinical endpoint is the time to death, while liver transplantation is treated as a (right) censoring mechanism. Because scarce donor organs are preferentially allocated to patients with rapidly deteriorating liver function, the censoring mechanism is expected to be highly informative and positively dependent on the risk of death. Thus, the observed censoring process may include both administrative or loss-to-follow-up censoring and potentially informative transplant-related censoring.
	
\begin{figure}[htbp]
		\centering
		\includegraphics[width=\textwidth]{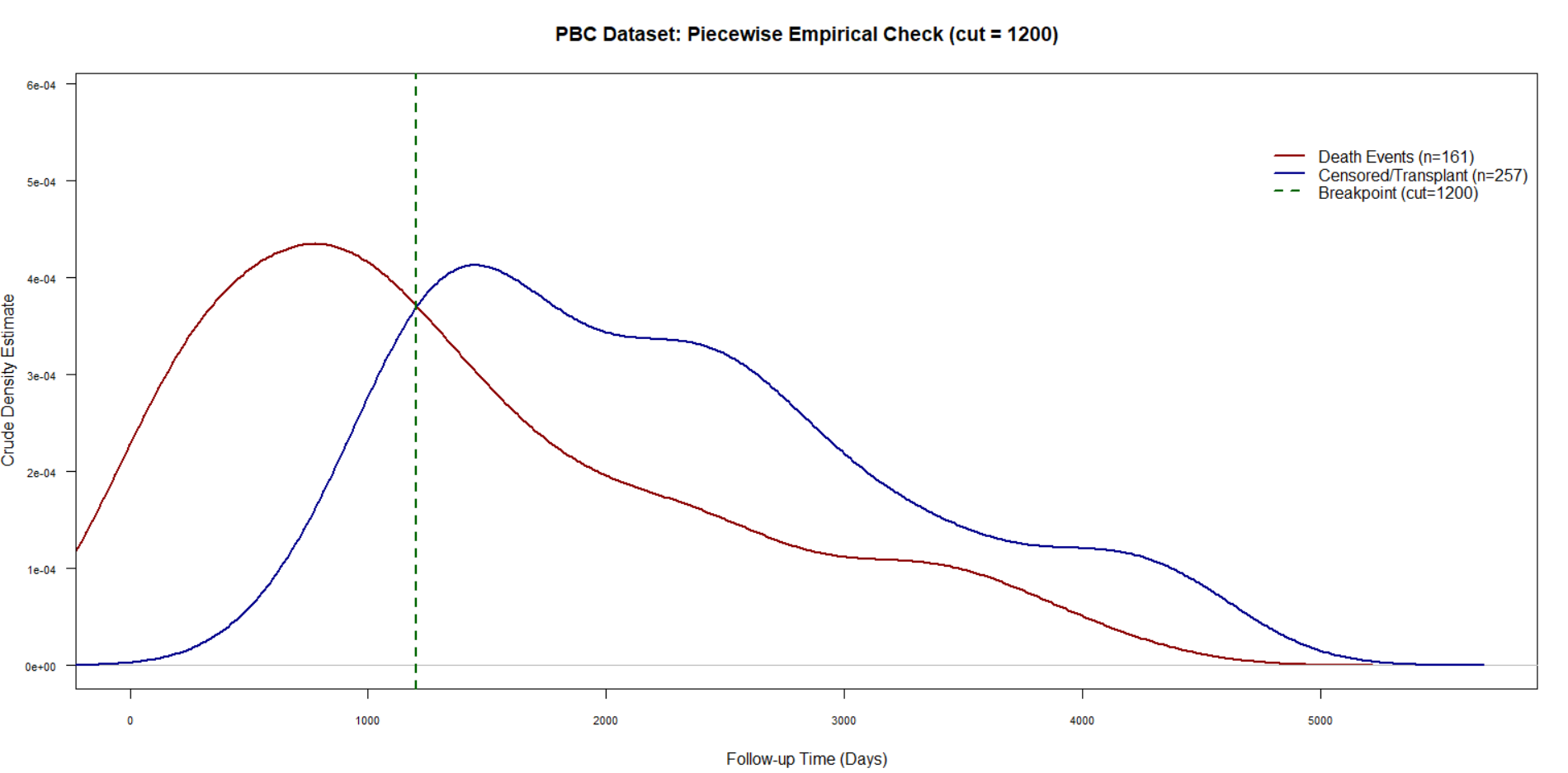}
		\caption{Crude plots: kernel estimates of the crude subdensities for observed deaths and censoring/transplantation times. The vertical dashed line marks the cut point at 1200 days. }
		\label{fig:trans}
	\end{figure}

	Prior to testing for independence, we performed an empirical diagnostic check of Assumption 1 by plotting the nonparametric kernel density estimates
	$$
	\hat{f}^{\mathrm{cr}}_{W}(x)=\frac{1}{m_W\lambda}\sum_{i:W_i=W}K\left(\frac{x-t_i}{\lambda}\right),
	$$
	for the observed event and censoring times in Figure \ref{fig:trans}, where $K$ is the Gaussian kernel function, $W$ denotes $T$ or $U$, $m_W$ is the corresponding number of observed events or censored observations, and $\lambda$ is the bandwidth. Visual inspection revealed that the crude density curves intersected at approximately 1200 days. This intersection indicates a structural shift in the relative rates of death and censoring over the study period, representing a severe violation of the global Koziol-Green proportional hazards assumption required by the standard formulation of the test.  
	
	To accommodate this non-proportional baseline structure, we employed a piecewise extension of our methodology (as discussed in Section 2.5), analogous to the piecewise modeling strategies used when the proportional hazards assumption is not valid (\cite{Collett}). We stratified the cohort at the structural breakpoint into an early phase ($X\leq 1200$ days) and a late phase ($X>1200$ days). Based on the clinical interpretation of transplantation timing, stronger evidence against $H_0$ was expected in the early phase than in the late phase. This phenomenon aligns closely with acute clinical progression. Patients with severe primary biliary cholangitis are uniquely susceptible to rapid decompensation and mortality at early durations. Consequently, they are prioritized for emergency liver transplantation precisely because their survival is actively threatened. This creates a highly informative, localized dependent censoring pattern early in the study timeline.
	
	The empirical ranks were recalculated strictly locally within each interval to preserve the theoretical uniform distribution under the null hypothesis as Section 2.5 indicates. The sub-test for the early phase yielded a significant test statistic ($p<0.05$)  even in the more strict Bonferroni adjustment, rejecting the null hypothesis of independence. On the other hand, the sub-test for the late phase produced a $p$-value substantially larger than $0.05$, providing no evidence against the null hypothesis. This non-rejection suggests that the rank-based evidence for informative censoring is concentrated mainly in the early phase, where  transplantation tends to occur earlier among patients at higher risk (see Table B7 in \ref{app:simulations}). 
	
	This empirical application suggests two main points. First, it is consistent with the view that liver transplantation during the early follow-up period is associated with the underlying risk of mortality. Second, methodologically speaking, this application illustrates that our proposed rank-based procedure can help identify departures from the rank-null condition in complex, real-world data, even when the global Koziol-Green assumption is violated.
	
	A supplementary analysis was performed to model the probability of censoring $P(\delta=0|X)$ through a generalized linear model, 
	where $X$ is the observed time as defined previously. This analysis revealed a statistically significant association in the total cohort ($p<0.001$), and further demonstrated that this significance is driven entirely by the early-phase subgroup $(X \leq 1200)$ days. Conversely, the late-phase subgroup $(X> 1200)$ showed no significant association ($p\approx 0.32$). These findings provide further confirmation that our proposed test accurately detects dependent censoring when it is present.
	
\begin{figure}[htbp]
		\centering
		\includegraphics[width=\textwidth]{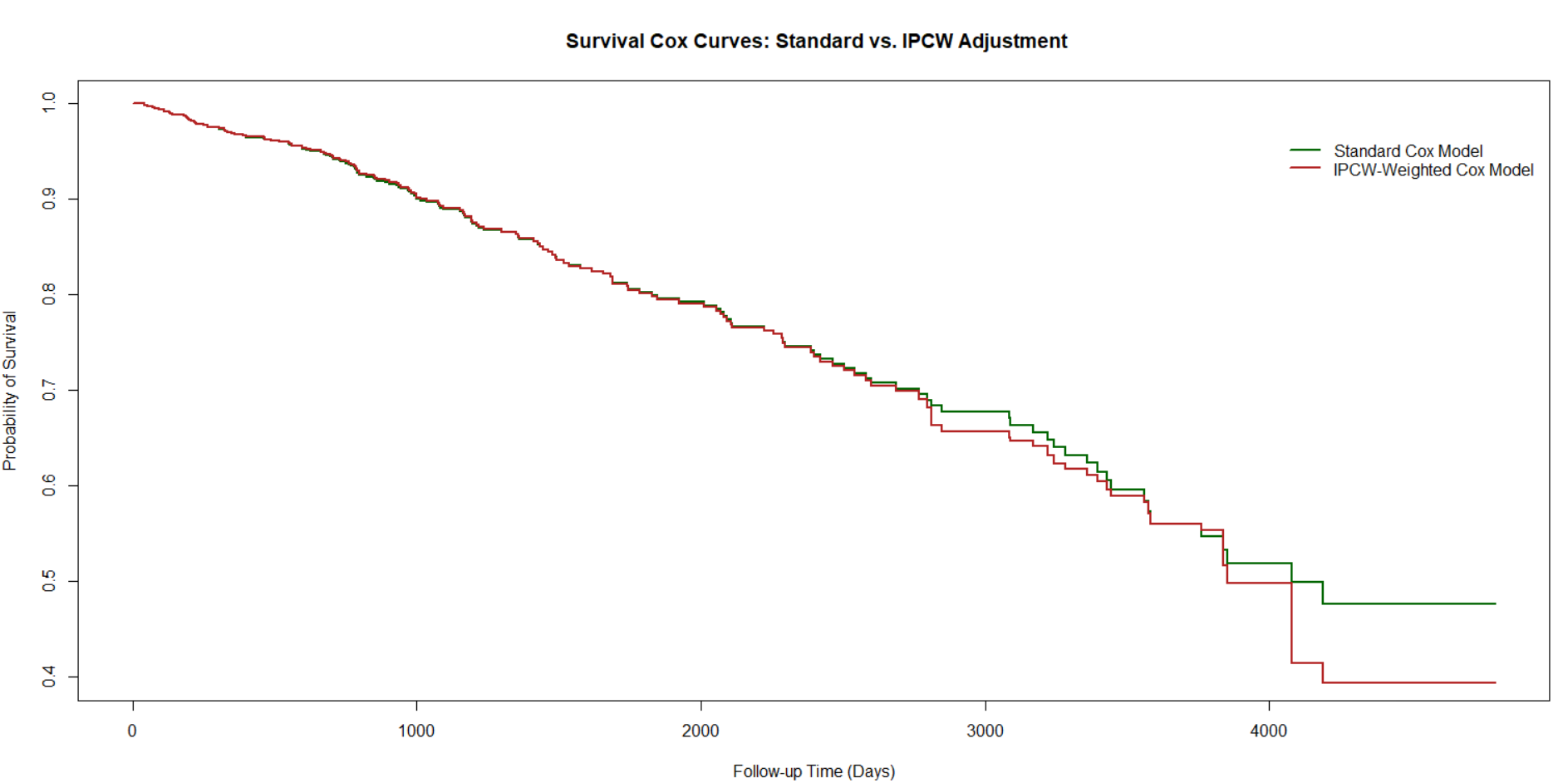}
		\caption{Cox vs IPCW: Survival curves for the median values of Bilirubin and Protime for no edema patients.}
		\label{fig:IPCW}
	\end{figure}

	Once the presence of informative censoring is established, subsequent steps should involve the proper estimation of survival quantities of interest, such as the marginal survival function of $T$. For this application, we compared the standard Cox proportional hazards model (\cite{Cox1972}) which assumes independent censoring against a Cox model utilizing inverse probability of censoring weights (IPCW), where $w(t \mid \mathbf{Z})=\frac{1}{P(U>t \mid \mathbf{Z})}$, $t$ represents an event time and $\mathbf{Z}$ denotes the vector of explanatory covariates. Following standard practice, the censoring survival probability, $P(U>t \mid \mathbf{Z})$, was estimated using a Weibull Accelerated Failure Time (AFT) model. To formulate these weights, we included crucial biomarkers highly likely to influence the censoring mechanism, such as bilirubin, prothrombin time, and edema (modeled as a binary indicator). The Naive Cox model is expressed as 
	\begin{equation*}
	h_{T}(t)=\exp(\beta_{0}+\beta_{1}X_{1}+\beta_{2}X_{2}+\beta_{3}X_{3})h_{T0}(t),
	\end{equation*}
	while the IPCW-adjusted version emerges by weighting with $w(t \mid \mathbf{Z})$. 
	Figure \ref{fig:IPCW} plots the estimated survival curves for patients without edema, held at the median values of bilirubin and prothrombin time. Although informative transplantation occurs predominantly during the early phase ($X \le 1200$ days), its impact on the estimated marginal survival curve manifests cumulatively in late follow-up, where the IPCW-adjusted curve drops noticeably below the standard Cox estimate. Because early transplantation selectively removes high-risk patients from the risk set, IPCW upweights uncensored individuals with comparable risk profiles across subsequent follow-up (with weights remaining well-behaved throughout, $\max w(t \mid \mathbf{Z}) \approx 42$). Accounting for these later deaths corrects the optimistic upward bias present in the naive Cox curve, reinforcing our early-phase diagnostic findings. Ultimately, this emphasizes the critical diagnostic role our proposed rank-based test plays in the broader survival analysis pipeline. 
	
	\section{Discussion}
	\label{sec:7}
	This rank-based test provides a distribution-free diagnostic method to assess the rank implications of the independence assumption using observable data without specifying the true (net) hazard distributions. The proposed method effectively detects departures compatible with dependent censoring mechanisms under the stated assumptions, provided that the model is correctly specified, i.e., the Koziol-Green model holds. This can help researchers evaluate the reliability of traditional estimators in the presence of informative missingness. Beyond its diagnostic utility, the mathematical architecture of this test highlights several critical methodological insights and caveats for survival analysis practice.  
	
	A primary strength of this approach is its reliance on crude (observable) quantities rather than net quantities. In survival analysis, researchers frequently attempt to diagnose dependency by inspecting marginal survival curves estimated via standard methods. However, such estimators implicitly assume independence between the event and censoring mechanisms. Utilizing them to verify assumptions prior to testing for dependent censoring introduces fundamental circular reasoning. In contrast, crude densities and hazards are entirely identifiable from the observed data pairs $(X,\delta)$, regardless of the underlying dependence structure. By employing nonparametric kernel density estimators to verify the proportionality of  crude hazards, our framework assesses the necessary conditions without pre-imposing the independence assumption.  
	
	Nevertheless, the proposed methodology comes with certain limitations. First, the procedure relies on Assumption \ref{assumption1}. Despite its theoretical appeal, the practical application of this test to clinical data requires careful handling. The validity of the test fundamentally requires the event and censoring mechanisms to follow a Koziol-Green proportional hazards structure. If empirical diagnostics reveal severe deviations from proportionality in the crude distributions such as crossed curves, the test results should be interpreted with extreme caution. The piecewise implementation discussed in Section 2.5 can definitely mitigate or even solve this problem. However, although visual inspection may be sufficient for illustrating the theoretical mechanics of the rank-based approach, reliance on visual assessment to identify structural breakpoints, such as the 1, 200-day mark in our PBC application, may introduce subjectivity and selection bias. Additionally, as demonstrated by our simulation results and Example 1, the rank-based nature of the proposed statistic may result in reduced power for small to moderate sample sizes. This represents a natural trade-off for obtaining a fully distribution-free diagnostic that does not require specification of the underlying baseline hazards. Violation of the proportional hazards structure condition leads to stark deviations from the theoretical uniform distribution even under independent conditions. In such scenarios, a rejection of the null hypothesis becomes confounded; it cannot be unambiguously attributed to dependent censoring, as it may merely reflect the underlying non-proportionality of the hazards. Therefore, the test serves as a highly effective diagnostic specifically when the event and censoring-time distributions share analogous functional shapes.
	
	In this work, we establish the methodological foundations of the proposed framework, while several aspects remain open for further investigation. Future research will focus on developing an objective and automated change-point detection procedure based on the numerical intersection of kernel density estimates, together with its theoretical validation, application to contemporary clinical datasets and implementation in a companion open-source CRAN package. Further work will also explore extensions or alternatives of the proposed test statistic to improve power in small to moderate samples. Furthermore, a systematic sensitivity analysis quantifying the test's tolerance to small departures from the Koziol--Green proportional hazards assumption is desirable, though pursuing this in full detail lies beyond the scope of the present paper. Finally, incorporating assumptions such as those  in \cite{dependentassumptions}, together with the use of  the  Copula--Graphic estimator (\cite{Rivest})  or more general approaches incorporating explanatory variables, such as the IPCW framework used in Section 4, may lead to an integrated methodological pipeline for detecting and subsequently addressing dependent censoring in survival analysis.
	
	\vspace{2em}
	\noindent \textbf{Data Availability:} The primary biliary cirrhosis (PBC) dataset analysed during the current study is publicly available. The simulated datasets generated during the current study are available from the corresponding author on reasonable request.
	
	\vspace{1em}
	\noindent \textbf{Software Availability:} The R code used for the simulations and data analysis is available from the corresponding author upon reasonable request.
	
	\newpage
	\appendix
	\renewcommand{\thesection}{Appendix \Alph{section}}
	
	\section{Proofs}
	\label{app:proofs}
	
	\subsection*{Proof of Theorem 2}
	\begin{proof}
		By Sklar's theorem, the joint survival function of $(T,U)$ admits the representation $S_{T,U}(t,u) = C(S_T(t), S_U(u))$ for a survival copula $C$, which we use as an auxiliary tool to establish independence.	We have
		\begin{eqnarray*}
			f_{X}(x)=f_{X,\delta}(x,1)+f_{X,\delta}(x,0).
		\end{eqnarray*} 
		The densities $f_{X,\delta}(x,1)$ and $f_{X,\delta}(x,0)$ are the crude subdensities of $T$ and $U$, respectively. Therefore, 
		\begin{eqnarray*}
			f_{X,\delta}(x,1)=f^{\mathrm{cr}}_{T}(x)=h^{\mathrm{cr}}_{T}(x)S_{X}(x) \ \ \ \text{and} \ \ \
			f_{X,\delta}(x,0)=f^{\mathrm{cr}}_{U}(x)=h^{\mathrm{cr}}_{U}(x)S_{X}(x).
		\end{eqnarray*}
		From $P(\delta=1\mid X=x)=p$ and $f_X=f_T^{\mathrm{cr}}+f_U^{\mathrm{cr}}$, we obtain
		\begin{eqnarray*}
			h^{\mathrm{cr}}_{T}(x)=\frac{p}{1-p}h^{\mathrm{cr}}_{U}(x).        
		\end{eqnarray*}
		By Assumption 1,
		\begin{eqnarray*}
			h_T(x)=\frac{p}{1-p}h_U(x),
		\end{eqnarray*}
		and integration of the hazard relation gives
		\begin{equation}
			S_{T}(x) = S_{U}(x)^{\frac{p}{1-p}}.
		\end{equation}
		Setting (3) equal to the constant probability $p$ gives
		\begin{equation}
			(1-p)f_{T}(x)C_1\{S_T(x),S_U(x)\}=pf_{U}(x)C_2\{S_T(x),S_U(x)\}.
		\end{equation}  
		We differentiate the relationship in (6) and we conclude that 
		\begin{eqnarray*}
			-f_{T}(x)=-\frac{p}{1-p} S_{U}(x)^{\frac{p}{1-p}-1}f_{U}(x) \ \Rightarrow \
			f_{T}(x)=\frac{p}{1-p}\frac{S_{T}(x)}{S_{U}(x)}f_{U}(x)
		\end{eqnarray*}
		If we set $u=S_{T}(x)$ and $v=S_{U}(x)$, then (6) takes the following form
		\begin{equation}
			(1-p)\frac{p}{1-p} \frac{u}{v}f_{U}(x)C_1(u,v)=pf_{U}(x)C_2(u,v) \ \Rightarrow \ 
			uC_1(u,v)-vC_2(u,v)=0.
		\end{equation}
		Because the copula $C$ is invariant to the marginal scaling parameter $\alpha$ (i.e., does not depend on $p$) and $p\in (0,1)\setminus \{\frac{1}{2}\}$ is arbitrary, for any pair $(u,v)\in (0,1)^2$ with $u\neq v$ there exists a unique $\alpha=\frac{\ln u}{\ln v} \in (0,\infty)$ such that $(u,v)=(v^\alpha,v)$. For this reason 
		 equation (8) is a first-order linear partial differential equation (PDE) on the set $\{(u,v)\in(0,1)^2:u\neq v\}$ and can be solved using the method of characteristics. The corresponding characteristic equations are 
		\begin{equation}
			\frac{du}{u}=-\frac{dv}{v}=\frac{dC}{0}.
		\end{equation}
		Hence, two independent invariants are obtained. From the last equality we get that
		\begin{eqnarray*}
			C(u,v)=c_{1}.
		\end{eqnarray*}
		From the first equality we get 
		\begin{eqnarray*}
			\int \frac{1}{u}du= -\int \frac{1}{v}dv \ \Rightarrow \ 
			\ln u=-\ln v+c_{2} \ \Rightarrow \ 
			c_{2}=\ln(uv).
		\end{eqnarray*}
		Therefore, for some function $F$, we get $C(u,v)=F(\ln(uv))$. We use the  boundary condition that is valid for every copula,
		\begin{eqnarray*}
			C(u,1)=F(\ln u)=u.
		\end{eqnarray*} 
		Setting $x=\ln u$, we obtain $F(x)=e^{x}$. As a result 
		\begin{eqnarray*}
			C(u,v)=F(\ln(uv))=e^{\ln(uv)}=uv,
		\end{eqnarray*}
Substituting this back into the joint survival representation yields $S_{T,U}(t,u) = C(S_T(t), S_U(u)) = S_T(t)S_U(u)$ for all $t,u \ge 0$, which establishes that $T$ and $U$ are independent and completes the proof.
	\end{proof}        
	
	\subsection*{Proof of Theorem 3}
	\begin{proof}
		For the ranks we have
		\begin{eqnarray*}
			P \left( R^{*}(T)=k|\delta=1 \right) & = & P \left( \delta\sum_{i=1}^{N}I(X_{i}\leq X)=k|\delta=1 \right)
			\ = \ P \left( \sum_{i=1}^{N}I(X_{i}\leq X)=k|\delta=1 \right) \\ & = & P \left( R(X)=k|\delta=1 \right) \ = \  \frac{P(R(X)=k,\delta=1)}{P(\delta=1)},
		\end{eqnarray*}
		where $(X,\delta)$ denotes the pair for a generic individual in the sample. For notational simplicity, the individual index is suppressed. The probability in the numerator by the law of iterated expectations, equals to
		\begin{eqnarray*}
			P \left( R(X)=k,\delta=1 \right) &=& E \left( I(R(X)=k,\delta=1) \right) \ = \ E \left( E(I(R(X)=k,\delta=1)|X) \right) \\
			&=& \int_{0}^{\infty}        P(R(X)=k,\delta=1|X=x)f_{X}(x)dx.
		\end{eqnarray*}
		Furthermore, we can factor the probability        $P(R(X)=k,\delta=1|X=x)$ in the product of two parts $P(R(X)=k|X=x),P(\delta=1|X=x)$, because, conditional on $X=x$, the rank contribution from the remaining observations is independent of the event indicator for the selected individual.
		
		The probability $P(R(X)=k|X=x)$ corresponds to the event that the rank of $X$ would be exactly $k$ at a fixed time $x$. Conditional on $X=x$, the rank $R(X)$ is distributed as one plus a binomial random variable with probability of success the CDF of $X$, $F_{X}(x)$ with $N-1$ trials, because the selected observation is always included. As a result 
		\begin{eqnarray*}
			P(R(X)=k|X=x)= \binom{N-1}{k-1} F_{X}(x)^{k-1}S_{X}(x)^{N-k}.
		\end{eqnarray*}
		On the other hand the probability $P(\delta=1|X=x)$ under the null hypothesis is constant. Under independence and the Koziol--Green assumption it can take the form
		\begin{equation}
			P(\delta=1|X=x)=\frac{h_{T}(x)}{h_{T}(x)+h_{U}(x)},
		\end{equation}  
		as previously displayed. As a result, the distribution of the observed event ranks up to a constant becomes
		\begin{eqnarray*}
			\int_{0}^{\infty}F_{X}(x)^{k-1}S_{X}(x)^{N-k}\frac{h_{T}(x)}{h_{T}(x)+h_{U}(x)}f_{X}(x)dx.
		\end{eqnarray*}
		If we set $v=F_{X}(x)\Leftrightarrow x=F_{X}^{-1}(v)$ we get by substitution the
		following form 
		\begin{eqnarray*}
			\int_{0}^{1}v^{k-1}(1-v)^{N-k}\frac{h_{T}(F_{X}^{-1}(v))}{h_{T}(F_{X}^{-1}(v))+h_{U}(F_{X}^{-1}(v))}dv.
		\end{eqnarray*}
		If $\frac{h_{T}(x)}{h_{T}(x)+h_{U}(x)}=p$ is constant then this probability is multiplied with $1/P(\delta=1)$ and this factor cancels. This leaves us with the quantity $\frac{(N-1)!}{(k-1)!(N-k)!}B(k,N-k+1)$, which equals to $1/N$. This follows because the conditional event-probability factor inside the integral is constant and equals $p$. Furthermore the integral   
		\begin{eqnarray*}
			\frac{1}{B(k,N-k+1)}\int_{0}^{1}v^{k-1}(1-v)^{N-k}dv,
		\end{eqnarray*}
		equals to one because it corresponds to the Beta distribution with parameters $k,N-k+1$, and the beta function $B(k,N-k+1)$ equals to     
		\begin{eqnarray*}
			B(k,N-k+1)=\frac{\Gamma(k)\Gamma(N-k+1)}{\Gamma(k+N-k+1)} \ = \ \frac{(k-1)!(N-k)!}{N!}.
		\end{eqnarray*}
		So the observed event rank is discrete uniform on $\{1,\ldots,N\}$.  In an analogous manner for censored observations $U$ we define the actual observed ranks as $R(U_{j})=R^{*}(U_{j})|\delta_{j}=0$ for each $j$. The same arguments as before can be applied to prove that the ranks of $U$ have the discrete uniform distribution but now instead of (10) inside the integral we have the quantity,
		\begin{eqnarray*}
			P(\delta=0|X=x)=\frac{h_{U}(x)}{h_{T}(x)+h_{U}(x)}.
		\end{eqnarray*} 
	\end{proof}
	
	\newpage
	\section{Additional Tables and Simulation Results}
	\label{app:simulations}
	\setcounter{table}{0}
	\renewcommand{\thetable}{B\arabic{table}}
	
	\begin{table}[H]
		\caption{Rejection Rates across Scenarios (Iterations: 10000, Target Censoring: \textbf{40\%}, $\tau$ = 0.75)}
		\label{tab:rejection_rates2}
		\centering
		\begin{tabular}{cccccc}
			\toprule
			\textbf{Sample Size} & \textbf{Exponential} & \textbf{Clayton} & \textbf{Frank} & \textbf{Gaussian} & \textbf{Weibull}\\
			\textbf{(N)} & \textbf{(Type I Error)} & \textbf{(Power)} & \textbf{(Power)} & \textbf{(Power)} & \textbf{(Misspecified)}\\
			\midrule
		50 & 0.047 & 0.076 & 0.060 & 0.066 & 0.98\\
		100 & 0.051 & 0.098 & 0.066 & 0.075 & 1.00\\
		200 & 0.052 & 0.153 & 0.078 & 0.108 & 1.00\\
		500 & 0.051 & 0.310 & 0.118 & 0.195 & 1.00\\
		1000 & 0.050 & 0.547 & 0.184 & 0.337 & 1.00\\
		\addlinespace
		10000 & 0.047 & 1.000 & 0.929 & 0.999 & 1.00\\
			\bottomrule
		\end{tabular}
	\end{table}
	
	\begin{table}[H]
		\caption{Rejection Rates across Scenarios (Iterations: 10000, Target Censoring: \textbf{60\%}, $\tau$ = 0.75)}
		\label{tab:rejection_rates4}
		\centering
		\begin{tabular}{cccccc}
			\toprule
			\textbf{Sample Size} & \textbf{Exponential} & \textbf{Clayton} & \textbf{Frank} & \textbf{Gaussian} & \textbf{Weibull}\\
			\textbf{(N)} & \textbf{(Type I Error)} & \textbf{(Power)} & \textbf{(Power)} & \textbf{(Power)} & \textbf{(Misspecified)}\\
			\midrule
		50 & 0.045 & 0.071 & 0.063 & 0.059 & 0.992\\
		100 & 0.049 & 0.097 & 0.065 & 0.076 & 1.000\\
		200 & 0.052 & 0.145 & 0.079 & 0.105 & 1.000\\
		500 & 0.051 & 0.307 & 0.120 & 0.189 & 1.000\\
		1000 & 0.051 & 0.538 & 0.195 & 0.318 & 1.000\\
		\addlinespace
		10000 & 0.053 & 1.000 & 0.915 & 0.998 & 1.000\\
		
			\bottomrule
		\end{tabular}
	\end{table}
	
	\begin{table}[H]
		\caption{Rejection Rates across Scenarios (Iterations: 10000, Target Censoring: \textbf{30\%}, $\tau$ = -0.75)}
		\label{tab:rejection_rates5}
		\centering
		\begin{tabular}{cccccc}
			\toprule
			\textbf{Sample Size} & \textbf{Exponential} & \textbf{Clayton} & \textbf{Frank} & \textbf{Gaussian} & \textbf{Weibull}\\
			\textbf{(N)} & \textbf{(Type I Error)} & \textbf{(Power)} & \textbf{(Power)} & \textbf{(Power)} & \textbf{(Misspecified)}\\
			\midrule
		50 & 0.044 & N/A & 0.122 & 0.101 & 0.952\\
		100 & 0.046 & N/A & 0.206 & 0.158 & 1.000\\
		200 & 0.052 & N/A & 0.368 & 0.274 & 1.000\\
		500 & 0.050 & N/A & 0.741 & 0.586 & 1.000\\
		1000 & 0.050 & N/A & 0.959 & 0.867 & 1.000\\
		\addlinespace
		10000 & 0.052 & N/A & 1.000 & 1.000 & 1.000\\
		
			\bottomrule
		\end{tabular}
	\end{table}
	
	\begin{table}[H]
		\caption{Rejection Rates across Scenarios (Iterations: 10000, Target Censoring: \textbf{40\%}, $\tau$ = -0.75)}
		\label{tab:rejection_rates6}
		\centering
		\begin{tabular}{cccccc}
			\toprule
			\textbf{Sample Size} & \textbf{Exponential} & \textbf{Clayton} & \textbf{Frank} & \textbf{Gaussian} & \textbf{Weibull}\\
			\textbf{(N)} & \textbf{(Type I Error)} & \textbf{(Power)} & \textbf{(Power)} & \textbf{(Power)} & \textbf{(Misspecified)}\\
			\midrule
		50 & 0.050 & N/A & 0.067 & 0.063 & 0.983\\
		100 & 0.051 & N/A & 0.089 & 0.076 & 1.000\\
		200 & 0.051 & N/A & 0.133 & 0.109 & 1.000\\
		500 & 0.050 & N/A & 0.256 & 0.191 & 1.000\\
		1000 & 0.047 & N/A & 0.466 & 0.344 & 1.000\\
		\addlinespace
		10000 & 0.049 & N/A & 1.000 & 0.999 & 1.000\\
		
			\bottomrule
		\end{tabular}
	\end{table}
	
	\begin{table}[H]
		\caption{Rejection Rates across Scenarios (Iterations: 10000, Target Censoring: \textbf{50\%}, $\tau$ = -0.75)}
		\label{tab:rejection_rates7}
		\centering
		\begin{tabular}{cccccc}
			\toprule
			\textbf{Sample Size} & \textbf{Exponential} & \textbf{Clayton} & \textbf{Frank} & \textbf{Gaussian} & \textbf{Weibull}\\
			\textbf{(N)} & \textbf{(Type I Error)} & \textbf{(Power)} & \textbf{(Power)} & \textbf{(Power)} & \textbf{(Misspecified)}\\
			\midrule
		50 & 0.050 & N/A & 0.053 & 0.050 & 0.991\\
		100 & 0.051 & N/A & 0.053 & 0.050 & 1.000\\
		200 & 0.050 & N/A & 0.051 & 0.046 & 1.000\\
		500 & 0.057 & N/A & 0.047 & 0.048 & 1.000\\
		1000 & 0.049 & N/A & 0.044 & 0.048 & 1.000\\
		\addlinespace
		10000 & 0.051 & N/A & 0.048 & 0.049 & 1.000\\
		
			\bottomrule
		\end{tabular}
	\end{table}
	
	\begin{table}[H]
		\caption{Rejection Rates across Scenarios (Iterations: 10000, Target Censoring: \textbf{60\%}, $\tau$ = -0.75)}
		\label{tab:rejection_rates8}
		\centering
		\begin{tabular}{cccccc}
			\toprule
			\textbf{Sample Size} & \textbf{Exponential} & \textbf{Clayton} & \textbf{Frank} & \textbf{Gaussian} & \textbf{Weibull}\\
			\textbf{(N)} & \textbf{(Type I Error)} & \textbf{(Power)} & \textbf{(Power)} & \textbf{(Power)} & \textbf{(Misspecified)}\\
			\midrule
		50 & 0.049 & N/A & 0.065 & 0.067 & 0.992\\
		100 & 0.048 & N/A & 0.094 & 0.078 & 1.000\\
		200 & 0.049 & N/A & 0.142 & 0.116 & 1.000\\
		500 & 0.050 & N/A & 0.275 & 0.214 & 1.000\\
		1000 & 0.051 & N/A & 0.491 & 0.356 & 1.000\\
		\addlinespace
		10000 & 0.052 & N/A & 1.000 & 0.999 & 1.000\\
			\bottomrule
		\end{tabular}
	\end{table}
	
	\begin{table}[H]
		\caption{Subtests for the corresponding intervals with cut point 1200.}
		\label{tab:pvalue}
		\centering
		\begin{tabular}{lcc}
			\toprule
			\textbf{Phases} & \textbf{Early phase} & \textbf{Late phase} \\
			\midrule
			\textbf{Sample size} & 122 & 296 \\
			\midrule
			\textbf{Events} & 89 & 72 \\
			\midrule
			\textbf{Censored} & 33 & 224 \\
			\midrule
			\textbf{Sum of censored ranks} & 2907 & 33724 \\
			\midrule
			\textbf{Expected sum under H0} & 2029.5 & 33264 \\
			\midrule
			\textbf{Z statistic} & 5.0575 & 0.7281 \\
			\midrule
			\textbf{Pvalue} & $4.24 \times 10^{-7}$ & 0.46\\
			\bottomrule
		\end{tabular}
	\end{table}
	
	\bibliographystyle{plainnat}
	\bibliography{references}

@article{dependentassumptions,
  title={Dependent censoring based on parametric copulas},
  author={Czado, Claudia and Van Keilegom, Ingrid},
  journal={Biometrika},
  volume={110},
  number={3},
  pages={721--738},
  year={2023},
  publisher={Oxford University Press},
doi={10.1093/biomet/asac067}
 }

@book{Collett,
  title={Modelling Survival Data in Medical Research},
  author={Collett, D.},
  edition={4th},
  year={2023},
  publisher={CRC Press},
doi={10.1201/9781003282525}
}

@article{2020identifiability,
  title={On semiparametric modelling, estimation and inference for survival data subject to dependent censoring},
  author={Deresa, Negera Wakgari and Van Keilegom, Ingrid},
  journal={Biometrika},
  volume={108},
  number={4},
  pages={965--979},
  year={2021},
  publisher={Oxford University Press},
doi={10.1093/biomet/asaa095}
}

@book{little2019,
  title={Statistical analysis with missing data},
  author={Little, R. J. and Rubin, D. B.},
  edition={3rd},
  year={2019},
  publisher={John Wiley \& Sons},
doi={10.1002/9781119482260}
}

@book{emura2018,
  title={Analysis of Survival Data with Dependent Censoring},
  author={Emura, T. and Chen, Y.-H.},
  year={2018},
  publisher={Springer},
doi={10.1007/978-981-10-7164-5}
}

@article{Shih2018,
  author    = {Shih, J.-H. and Lee, W. and Sun, L.-H. and Emura, T.},
  title     = {Fitting competing risks data to bivariate Pareto models},
  journal   = {Communications in Statistics - Theory and Methods},
  year      = {2019},
  volume    = {48},
  number    = {5},
  pages     = {1193--1220},
  doi       = {10.1080/03610926.2018.1425450}
}

@article{Willems2018,
  author    = {Willems, Sanne J. W. and Schat, A. and van Noorden, M. S. and Fiocco, Marta},
  title     = {Correcting for dependent censoring in routine outcome monitoring data by applying the inverse probability censoring weighted estimator},
  journal   = {Statistical Methods in Medical Research},
  year      = {2018},
  volume    = {27},
  number    = {2},
  pages     = {323--335},
  doi       = {10.1177/0962280216628900}
}

@article{Emura2017,
  author    = {Emura, Takeshi and Nakatochi, Masahiro and Murotani, Kenta and Rondeau, Virginie},
  title     = {A joint frailty--copula model between tumour progression and death for meta-analysis},
  journal   = {Statistical Methods in Medical Research},
  year      = {2017},
  volume    = {26},
  number    = {6},
  pages     = {2649--2666},
  doi       = {10.1177/0962280215604510}
}

@book{Joe2014,
  author    = {Joe, Harry},
  title     = {Dependence Modeling with Copulas},
  publisher = {CRC Press},
  year      = {2014},
  series    = {Monographs on Statistics and Applied Probability},
doi={10.1201/b17116}
}

@article{Domma2013,
  author    = {Domma, F. and Giordano, S.},
  title     = {A copula-based approach to account for dependence in stress-strength models},
  journal   = {Statistical Papers},
  year      = {2013},
  volume    = {54},
  number    = {3},
  pages     = {807--826},
  doi       = {10.1007/s00362-012-0463-0}
}

@article{Perme2011,
  title={On Estimation in Relative Survival},
  author={Perme, M. P. and Stare, J. and Esteve, J.},
  journal={Biometrics},
  volume={68},
  pages={113--120},
  year={2012},
doi={10.1111/j.1541-0420.2011.01640.x.}
}

@article{Braekers2011,
  author  = {Braekers, Roel and Gaddah, Auguste},
  title   = {Flexible Modeling in the Koziol-Green Model by a Copula Function},
  journal = {Communications in Statistics - Theory and Methods},
  year    = {2011},
  volume  = {40},
  pages   = {1218--1235},
  doi     = {10.1080/03610920903564750}
}

@book{Hastie2008,
  title={The elements of statistical learning},
  author={Hastie, T. and Tibshirani, R. and Friedman, J.},
  year={2008},
  publisher={Springer},
doi={10.1007/978-0-387-84858-7}
}

@book{nelsen2006,
  title={An Introduction to Copulas},
  author={Nelsen, R. B.},
  edition={2nd},
  year={2006},
  publisher={Springer New York},
doi={10.1007/0-387-28678-0}
}

@article{Siannis2005,
  title={Sensitivity analysis for informative censoring in parametric survival models},
  author={Siannis, F. and Copas, J. and Lu, G.},
  journal={Biostatistics},
  volume={6},
  pages={77--91},
  year={2005},
doi={10.1093/biostatistics/kxh019}
}

@article{Siannis2004,
  author    = {Siannis, Fotios},
  title     = {Applications of a Parametric Model for Informative Censoring},
  journal   = {Biometrics},
  year      = {2004},
  volume    = {60},
  number    = {3},
  pages     = {704--714},
  doi       = {10.1111/j.0006-341x.2004.00220.x}
}

@article{Escarela2003,
  title={Fitting competing risks with an assumed copula},
  author={Escarela, G. and Carri{\`e}re, J. F.},
  journal={Statistical Methods in Medical Research},
  volume={12},
  number={4},
  pages={333--349},
  year={2003},
doi={10.1191/0962280203sm335ra}
}

@book{lawless2003,
  title={Statistical Models and Methods for Lifetime Data},
  author={Lawless, J. F.},
  edition={2nd},
  year={2003},
  publisher={Wiley},
doi={10.1002/9781118033005}
}

@article{HuangWolfe2002,
  author    = {Huang, Xuelin and Wolfe, Robert A.},
  title     = {A Frailty Model for Informative Censoring},
  journal   = {Biometrics},
  year      = {2002},
  volume    = {58},
  number    = {3},
  pages     = {510--520},
  doi       = {10.1111/j.0006-341X.2002.00510.x}
}

@article{ScharfsteinRobins2002,
  author    = {Scharfstein, Daniel O. and Robins, James M.},
  title     = {Estimation of the failure time distribution in the presence of informative censoring},
  journal   = {Biometrika},
  year      = {2002},
  volume    = {89},
  number    = {3},
  pages     = {617--634},
  doi       = {10.1093/biomet/89.3.617}

}

@book{Crowder2001,
  author    = {Crowder, Martin J.},
  title     = {Classical Competing Risks},
  publisher = {Chapman and Hall/CRC},
  year      = {2001},
  doi       = {10.1201/9781420035902}
}

@article{Rivest,
  title={A martingale approach to the Copula-Graphic Estimator for the Survival Function under Dependent Censoring},
  author={Rivest, L. P. and Wells, M. T.},
  journal={Journal of Multivariate Analysis},
  volume={79},
  pages={138--155},
  year={2001},
doi={10.1006/jmva.2000.1959}
}

@article{RotnitzkyRobins1995,
  author    = {Rotnitzky, Andrea and Robins, James M.},
  title     = {Semiparametric regression estimation in the presence of dependent censoring},
  journal   = {Biometrika},
  year      = {1995},
  volume    = {82},
  number    = {4},
  pages     = {805--820},
  doi       = {10.1093/biomet/82.4.805}
}

@article{RobinsRotnitzky1992,
  author    = {Robins, James M. and Rotnitzky, Andrea},
  title     = {Recovery of Information and Adjustment for Dependent Censoring Using Surrogate Markers},
  journal   = { AIDS Epidemiology-Methodological Issues IDS Epidemiology-Methodological Issues, Ed. N. Jewell, K. Dietz andV. Farewell},
  year      = {1992},
  pages     = {297-331},
  doi       = {10.1007/978-1-4757-1229-2_14}
}

@article{Link1989,
  author    = {Link, William A.},
  title     = {A Model for Informative Censoring},
  journal   = {Journal of the American Statistical Association},
  year      = {1989},
  volume    = {84},
  number    = {407},
  pages     = {749--752},
  doi       = {10.1080/01621459.1989.10478829}
}

@article{1989prognosis,
  title={Prognosis in primary biliary cirrhosis: Model for decision making},
  author={Dickson, E. Rolland and Grambsch, Patricia M. and Fleming, Thomas R. and Fisher, Lloyd D. and Langworthy, Alice},
  journal={Hepatology},
  volume={10},
  number={1},
  pages={1--7},
  year={1989},
  doi={10.1002/hep.1840100102}
}

@article{MarshallOlkin1988,
  author    = {Marshall, Albert W. and Olkin, Ingram},
  title     = {Families of Multivariate Distributions},
  journal   = {Journal of the American Statistical Association},
  year      = {1988},
  volume    = {83},
  number    = {403},
  pages     = {834--841},
  doi       = {10.1080/01621459.1988.10478671}
}

@book{Cox1984,
  title={Analysis of Survival Data},
  author={Cox, D. R. and Oakes, D.},
  year={1984},
  publisher={CRC Press},
doi={10.1201/9781315137438}
}

@article{koziol1976,
  title={A Cramer-von Mises statistic for randomly censored data},
  author={Koziol, J. A. and Green, S. B.},
  journal={Biometrika},
  volume={63},
  number={3},
  pages={465--474},
  year={1976},
doi={10.1093/biomet/63.3.465}
}

@article{peterson1976,
  title={Bounds for a joint distribution function with fixed sub-distribution functions: Application to competing risks},
  author={Peterson, A. V.},
  journal={Proceedings of the National Academy of Sciences},
  volume={73},
  number={1},
  pages={11--13},
  year={1976},
doi={10.1073/pnas.73.1.11}
}

@article{tsiatis1975,
  title={A nonidentifiability aspect of the problem of competing risks},
  author={Tsiatis, A.},
  journal={Proceedings of the National Academy of Sciences},
  volume={72},
  number={1},
  pages={20--22},
  year={1975},
doi={10.1073/pnas.72.1.20}
}

@book{Lehmann1975,
  title={Nonparametrics},
  author={Lehmann, E. L. and D'Abrera, H. J. M.},
  year={1975},
  publisher={Holden-Day, Inc.},
doi={10.1002/zamm.19770570922}
}

@book{Brent1973,
  title={Algorithms for Minimization Without Derivatives},
  author={Brent, R. P.},
  year={1973},
  publisher={Prentice-Hall}
}

@article{Cox1972,
  author  = {Cox, David R.},
  title   = {Regression Models and Life-Tables},
  journal = {Journal of the Royal Statistical Society: Series B (Methodological)},
  year    = {1972},
  volume  = {34},
  number  = {2},
  pages   = {187--202},
  doi     = {10.1111/j.2517-6161.1972.tb00899.x}
}

@article{sklar1959,
  title={Fonctions de r{\'e}partition {\`a} n dimensions et leurs marges},
  author={Sklar, A.},
  journal={Publ. Inst. Statist. Univ. Paris},
  volume={8},
  pages={229--231},
  year={1959}
}

@article{kaplan1958,
  title={Nonparametric estimation from incomplete observations},
  author={Kaplan, E. L. and Meier, P.},
  journal={Journal of the American Statistical Association},
  volume={53},
  number={282},
  pages={457--481},
  year={1958},
doi={10.1080/01621459.1958.10501452}
}
	
\end{document}